\documentclass{optica-article}

\journal{opticajournal} 

\articletype{Research Article}
\usepackage{siunitx}
\usepackage{lineno}
\usepackage{orcidlink}

\begin{document}
\title{Stable windowless liquid sheets for spectroscopy of highly viscous aqueous solutions}
\author{Kilian Scheffter\authormark{1,2,3*}, Julian Kirchner\authormark{1,2*}, Jonathan Will\orcidlink{0009-0008-2215-3151}\authormark{1,2}, Elahe Afshar\authormark{1,2}, Azim Onur Yazici\authormark{1}, Leonhard Möckl\authormark{1,2}, and Hanieh Fattahi\authormark{1,2,+}}

\address{\authormark{1}Max Planck Institute for the Science of Light, Staudtstrasse 2, 91058 Erlangen, Germany\\
\authormark{2}Friedrich-Alexander-Universität Erlangen-Nürnberg, Germany\\
\authormark{3}Erlangen Graduate School in Advanced Optical Technologies (SAOT), Erlangen, Germany\\
\authormark{*}These authors contributed equally to this work.}
\email{\authormark{+}hanieh.fattahi@mpl.mpg.de}
\date{November 2026}

\begin{abstract*}
Field-resolved spectroscopy of aqueous solutions is challenging due to strong water absorption and optical artifacts introduced by conventional window-based sample cells, particularly when investigating highly concentrated and viscous samples. Here, we present a stable, windowless liquid-sheet platform for field-resolved spectroscopy of strongly absorbing aqueous solutions. The system combines a monolithic 3D-printed colliding-jet nozzle with a dual-pump recirculation configuration, enabling continuous sample renewal and stable operation even at high solute concentrations. Spatially resolved quantitative phase imaging revealed a nearly planar interaction region. Under steady-state conditions, the central region of the sheet remained flat and stable, with a root-mean-square thickness variation of $2.9 \pm \SI{1.0}{\micro\metre}$ within a $1\times\SI{1}{mm^2}$ area. Absolute sheet thickness was determined by field-resolved terahertz spectroscopy, yielding $\SI{69}{\micro\metre}$ for a saturated aqueous sucrose solution. The spectroscopic capabilities of the platform were further demonstrated through various field-resolved terahertz transmission measurements of concentrated aqueous solutions of sucrose, glucose, galactose, and gluconic acid. The measurements revealed concentration-dependent THz signals and distinguishable transmission responses among different solutes, including the structurally similar monosaccharides glucose and galactose. These results establish a robust platform for spectroscopy of highly concentrated aqueous solutions, opening opportunities for investigating solute-dependent dielectric responses and intermolecular interactions in biologically relevant liquid environments.
\end{abstract*}

\section{Introduction}

Water provides the dynamic molecular environment in which numerous biological and chemical processes take place. Understanding the interactions between dissolved molecules and their surrounding hydration shells is essential for investigating molecular dynamics, intermolecular hydrogen bonding, and solute--solvent interactions \cite{jepsen_terahertz_2011,neu_tutorial_2018,Kepesidis2026Discretization}.
In this context, field-resolved spectroscopy offers a powerful approach for probing the optical response of aqueous systems. Recent advances in field-resolved spectroscopy have extended the capabilities of liquid-phase measurements from the near-infrared to terahertz spectral regions, enabling direct, time-resolved measurements of the electric field \cite{herbst2022recent,srivastava_near-petahertz_2024,
keiber2016electro,alismail2020multi,Scheffter2025Multimodal,
Gommel2025Photonic,Herbst_25,
Herbst2024_LabelFreeHyperspectralMicroscopy,
Jun2025_FemtosecondFieldoscopy,koch_terahertz_2023,
Barbiero2020Broadband,Khalili2026Intracavity}. However, the strong absorption of water presents a significant challenge for transmission measurements, requiring thin and well-defined sample geometries to maintain sufficient signal transmission.

Conventional sample geometries, such as thin enclosed cells and cuvettes, introduce additional experimental limitations. Their optical windows can contribute to parasitic absorption, dispersion, birefringence, and multiple reflections, potentially obscuring the intrinsic spectroscopic response of the liquid. Furthermore, prolonged or repeated pulsed excitation of static samples can induce cumulative thermal gradients and acoustic density perturbations, compromising measurement reproducibility. Continuously flowing liquid systems mitigate these effects by replenishing the interaction volume between successive laser pulses, thereby providing a fresh, minimally perturbed sample for each measurement \cite{novelli_terahertz_2022}.
In particular, windowless liquid jets provide direct optical access to the sample while reducing susceptibility to sample degradation and radiation damage \cite{konold_3d-printed_2023,gierke_liquid_2025,gallo_development_2024}.
However, conventional cylindrical microjets have strongly curved liquid--air interfaces that act as cylindrical lenses, introducing refraction and astigmatic distortions that complicate quantitative transmission measurements.

Free-flowing liquid sheets offer an attractive alternative by providing an extended, nearly planar interaction region with a short optical path length \cite{kondoh_liquid-sheet_2014}.
Such sheets can be generated through the collision of two liquid jets at a controlled angle, where the redistribution of fluid momentum produces a thin, leaf-shaped lamella bounded by thicker stabilizing rims. The resulting geometry reduces curvature-induced optical distortions and provides an unobstructed interaction region suitable for transmission spectroscopy at near-normal incidence \cite{yang_liquid_2014,fujiwara_vacuum-compatible_2025}.
Although liquid-sheet systems have been successfully implemented for various spectroscopic applications, operating them with highly concentrated, viscous aqueous solutions introduces distinct fluidic challenges. Moderate increases in viscosity damp surface waves and improve sheet smoothness. Near saturation, however, viscous forces begin to dominate over inertia and surface tension raising the flow resistance, altering the sheet's geometry and thickness, and hindering stable and bubble-free flow.
Furthermore, pump induced flow pulsations and pressure fluctuations can destabilize the sheet, limiting the applicability of conventional liquid-jet systems to highly viscous samples.

These challenges are particularly relevant for concentrated aqueous carbohydrate solutions, which provide useful model systems for investigating solute-dependent molecular interactions and hydration dynamics \cite{song_terahertz_2018,jepsen_investigation_2007}.
Carbohydrates are essential components of biological structures such as the glycocalyx, where they contribute to cell recognition, signaling, and immune interactions. Even subtle differences in monosaccharide structure, such as the orientation of a single hydroxyl group distinguishing glucose from galactose, can lead to distinct physicochemical properties and biological functions.
Investigating the THz response of these molecules in aqueous environments may therefore provide insight into how molecular structure and solute--solvent interactions influence the dielectric properties of concentrated solutions. However, resolving subtle differences in their spectroscopic responses requires a stable, well-characterized sample geometry capable of accommodating highly viscous liquids while minimizing variations in the optical interaction length.

In this work, we present the design, hydrodynamic characterization, and spectroscopic application of a stable, windowless liquid-sheet platform specifically developed for highly concentrated aqueous solutions. A monolithic 3D-printed colliding-jet nozzle is combined with a dual-pump recirculation system to provide continuous liquid delivery while minimizing flow pulsations and reducing the risk of suction-side cavitation.
The spatial geometry and temporal stability of the resulting sheet are characterized using quantitative phase imaging (QPI), providing spatially resolved maps of relative thickness changes and the usable optical interaction region. The absolute thickness is determined via field-resolved THz spectroscopy.

We further demonstrate the spectroscopic capabilities of the platform through various field-resolved THz transmission measurements of concentrated aqueous solutions of sucrose, glucose, galactose, and gluconic acid. The observation of concentration-dependent attenuation and distinguishable transmission responses among the investigated solutes demonstrates the sensitivity of the approach. By combining stable liquid-sheet generation with spatially resolved characterization, this work establishes an experimental platform for investigating the THz response of highly viscous aqueous systems and provides a foundation for future studies of solute-dependent dielectric properties and intermolecular interactions in biologically relevant liquid environments.

\section{Liquid Jet and Fluidic System Design}

\begin{figure}[t]
    \centering
    \includegraphics{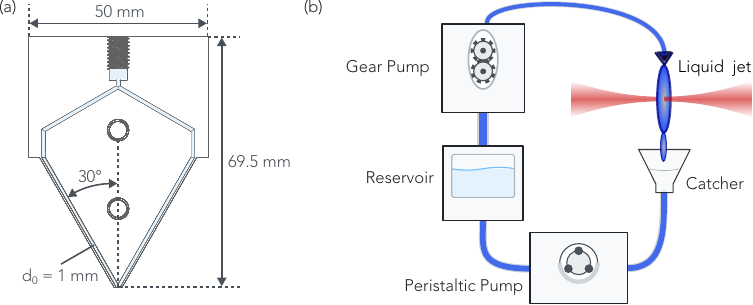}
    \caption{
Experimental configuration of the windowless liquid-sheet system.
(a) Technical drawing of the monolithic 3D-printed colliding-jet nozzle, showing the two integrated flow channels, each with an inner diameter of $d_0 = \SI{1}{\milli\metre}$ and an impingement half-angle of $\alpha = \SI{30}{\degree}$ (total collision angle $2\alpha = \SI{60}{\degree}$).
(b) Schematic of the dual-pump fluidic recirculation system. The gear pump provides continuous, low-pulsation delivery of the viscous solution to the nozzle, where the colliding jets form a thin, free-flowing liquid sheet. A secondary peristaltic pump transfers the liquid collected in the catcher back to the reservoir, minimizing suction-side pressure losses and reducing the risk of cavitation to ensure stable, continuous operation.
}
    \label{fig:Figure1}
\end{figure}

To overcome the limitations of conventional sample cells when handling viscous and strongly absorbing aqueous solutions, we developed a windowless, free-flowing liquid sheet using a custom-designed, 3D-printed colliding-jet nozzle (see Fig.~\ref{fig:Figure1}(a)) \cite{kondoh_liquid-sheet_2014}. 
The nozzle was fabricated in-house by digital light processing (DLP) stereolithography on a 3D printer (Asiga PRO 4K XL, $\SI{385}{\nano\metre}$ UV source) using a clear photopolymer resin (Luxaprint Mould UV clear, DETAX). Printing was performed with a layer height of $\SI{50}{\micro\metre}$ and the printer's native lateral (XY) resolution of $\SI{45}{\micro\metre}$, enabling reproducible fabrication of microfluidic geometries \cite{gallo_development_2024, konold_3d-printed_2023, gierke_liquid_2025}. Unlike conventional colliding-jet configurations, which require precise alignment of two independent capillaries, the monolithic design integrates both flow channels into a single structure, fixing their relative positions and establishing a well-defined impingement angle of $2\alpha=\SI{60}{\degree}$ with an inner channel diameter of $\SI{1}{\milli\metre}$ \cite{kondoh_liquid-sheet_2014, yang_liquid_2014}. By eliminating the need for independent mechanical adjustment of the two jets, this integrated geometry improves the reproducibility of liquid-sheet formation, simplifies nozzle installation, and facilitates consistent positioning of the liquid sheet within the beam path \cite{gallo_development_2024}.

The macroscopic geometry and hydrodynamic stability of the resulting liquid sheet are governed by the interplay between the inertia of the impinging jets, surface tension, and viscous forces. The relative importance of inertial and surface-tension forces is commonly characterized by the Weber number \cite{yang_liquid_2014, kebriaee_liquid_2021}. For highly viscous, saturated aqueous solutions, sufficient jet momentum is required to promote lateral spreading and sustain a stable, extended liquid sheet. Accordingly, a continuous volumetric flow rate of approximately $\SI{220}{\milli\litre\per\min}$ was employed to achieve stable sheet formation.

A major challenge at these flow rates is maintaining a continuous and stable liquid supply with minimal pressure fluctuations. Conventional reciprocating high-performance liquid chromatography (HPLC) pumps can introduce periodic pressure pulsations associated with piston stroke reversals. In our experiments, these pulsations were particularly detrimental for highly viscous solutions, inducing pronounced fluctuations in sheet thickness and, in severe cases, causing the liquid sheet to collapse entirely. To mitigate these instabilities, we implemented a gear pump capable of providing a more continuous and uniform flow \cite{buchmann_improvements_2022}. However, pumping highly viscous liquids through the narrow $\SI{1}{\milli\metre}$ flow channels introduces substantial hydraulic resistance and associated pressure losses. According to the Hagen--Poiseuille law, the pressure drop under laminar flow conditions scales linearly with the dynamic viscosity at a fixed volumetric flow rate. This effect is particularly critical on the suction side of the pump, where excessive pressure losses can reduce the local pressure sufficiently to promote the release of dissolved gases or, under more extreme conditions, vapor cavitation \cite{brennen_cavitation_1995}. The resulting gas or vapor bubbles disrupt the continuous liquid supply and introduce asymmetries in the momentum of the two impinging jets, destabilizing the liquid sheet and potentially causing its complete collapse.

To mitigate suction-side pressure losses and suppress bubble formation, a secondary peristaltic pump was integrated into the fluidic recirculation loop to actively transfer the liquid collected in the jet catcher back to the reservoir (see Fig.~\ref{fig:Figure1}b). This dual-pump configuration provides two key advantages. First, positioning the gear pump close to the reservoir minimizes the length and hydraulic resistance of the suction line, reducing the risk of gas release and cavitation. This enhances long-term flow stability and ensures the continuous formation of a stable, windowless liquid sheet. Second, actively removing liquid from the jet catcher minimizes the dispersion of liquid droplets into the surrounding spectroscopy setup, thereby reducing contamination and facilitating efficient nitrogen purging when required. The overall fluidic architecture presented here was conceptually inspired by the vacuum-compatible liquid-jet delivery systems developed for soft X-ray spectroscopy in Ref.~\cite{fujiwara_vacuum-compatible_2025}.

\section{Spatial Characterization and Stability of the Liquid Sheet}

\begin{figure}[t]
    \centering
    \includegraphics[]{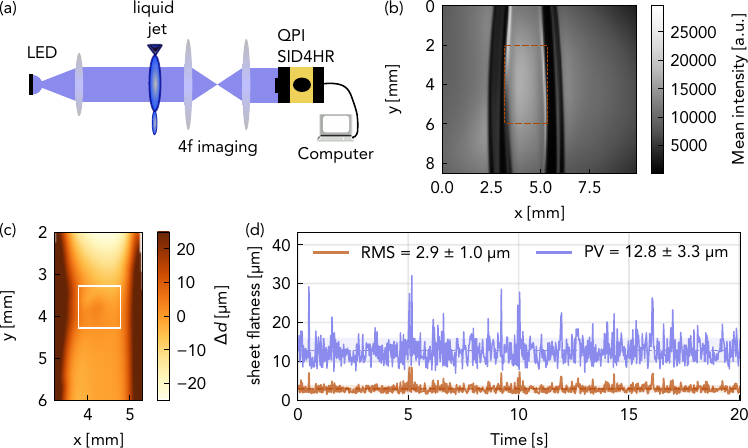}
    \caption{
Spatial and temporal characterization of the free-flowing liquid sheet.
(a) Schematic of the 4f quantitative phase imaging (QPI) setup.
(b) Transmitted-light intensity image of the liquid sheet. The inset indicates the region used for phase analysis.
(c) Temporally averaged relative thickness map $\Delta d(x,y)$ obtained from QPI. The white box indicates the $1\times\SI{1}{mm^2}$ region selected for the temporal sheet flatness analysis.
(d) Temporal evolution of the sheet flatness, quantified by the spatial root-mean-square (RMS) and peak-to-valley (PV) thickness variation within the $1\times\SI{1}{\milli\metre\squared}$ region. Values denote temporal mean $\pm$ standard deviation.
    }
    \label{fig:Figure2}
\end{figure}

To characterize the spatial geometry and temporal stability of the free-flowing liquid sheet, we investigated its lateral width and relative thickness distribution. Previous hydrodynamic models predict a progressive decrease in sheet thickness with increasing distance from the jet collision point \cite{yang_liquid_2014, kebriaee_liquid_2021}. To characterize these properties experimentally, we employed quantitative phase imaging (QPI) in a 4f imaging configuration \cite{saleh_fundamentals_2019}, as illustrated in \autoref{fig:Figure2}a.

A blue light-emitting diode (LED; Broadcom, HLMP-HB75-UVBDD) with a peak emission wavelength of $\SI{470}{\nano\metre}$ was used for illumination. A part of its divergent emission was collimated by a lens. The liquid sheet was positioned in the object plane of the 4f imaging system consisting of two lenses with $\SI{100}{mm}$ of focal length. The QPI wavefront sensor (SID4HR, Phasics) was placed at the image plane \cite{phasics_phasestudio_2024}. This imaging configuration enabled non-contact acquisition of two-dimensional optical phase maps. A reference measurement acquired in the absence of the liquid sheet was used to compensate for static wavefront aberrations introduced by the illumination and imaging optics, isolating the phase contribution of the liquid sheet \cite{phasics_phasestudio_2024}. The resulting optical path difference (OPD) map provides spatially resolved information on relative thickness variations, which were converted into thickness differences using the refractive index of the liquid. All QPI measurements were performed using a saturated aqueous glucose solution.

To calibrate the spatial scale of the recorded phase maps, a resolution target with known dimensions was placed at the liquid-sheet position. This allowed the effective pixel size in the object plane to be determined, enabling accurate spatial calibration of the reconstructed thickness maps.

The relative thickness distribution and temporal stability of the liquid sheet were investigated by continuously acquiring QPI images over $\SI{20}{\second}$. The resulting relative thickness map and its temporal evolution were used to characterize the spatial variations and stability of the sheet, respectively.

\subsection*{Sheet Geometry and Thickness Distribution}

The result of the QPI characterization of the liquid sheet is summarized in \autoref{fig:Figure2}. The transmitted intensity distribution captured by the QPI camera is shown in \autoref{fig:Figure2}b. The liquid sheet exhibits a characteristic leaf-shaped geometry resulting from the interplay between the inertia of the impinging jets and surface tension. While the momentum of the colliding jets drives the lateral expansion of the liquid, surface tension acts to minimize the interfacial area, causing liquid to accumulate along the outer boundaries and form thick, stabilizing rims \cite{yang_liquid_2014}. Consequently, the sheet does not maintain a uniform thickness across its entire width. The strongly curved interfaces of these rims act as cylindrical lenses, refracting and redistributing the incident illumination. This effect reduces the optical intensity reaching the sensor in the corresponding regions, giving rise to the pronounced dark bands visible along the sheet boundaries. The inset shows the region used for phase analysis. The corresponding relative thickness map $\Delta d(x,y)$, is presented in \autoref{fig:Figure2}c. The map reveals gradual spatial variations in sheet thickness with the thickest region located toward the rims of the sheet. 
Around the center, the sheet exhibits its flattest region, which was therefore selected for the temporal flatness analysis (white box in \autoref{fig:Figure2}c). For each frame, the flatness within this $1\times\SI{1}{mm^2}$ region was quantified by the spatial root-mean-square (RMS) and peak-to-valley (PV) thickness variation, as shown in \autoref{fig:Figure2}d. Over the $\SI{20}{\second}$ acquisition period, the RMS and PV thickness variations amount to $2.9 \pm \SI{1.0}{\micro\metre}$ and $12.8 \pm \SI{3.3}{\micro\metre}$ respectively, demonstrating that the sheet remains flat throughout the measurement. Assuming a refractive index of $n\approx2$ for concentrated aqueous solutions in the THz range \cite{refIndex_Sucrose,acqueosGlucoseRefIn}, the RMS thickness variation corresponds to an RMS optical path difference of approximately $\lambda/100$ at $\SI{1}{\tera\hertz}$, remaining well below $\lambda/14$ at frequencies of several terahertz.

\section{Terahertz Field-Resolved Spectroscopy of Aqueous Solutions}

Carbohydrates play essential roles in numerous biological processes, particularly as key components of the glycocalyx, where they mediate cell recognition, signaling, and immune interactions. Even subtle differences in monosaccharide structure, such as the orientation of a single hydroxyl group that distinguishes glucose from galactose, can lead to distinct physicochemical properties and biological functions. The sensitivity of these properties to minor structural variations motivates the investigation of carbohydrate-specific spectroscopic signatures in the terahertz (THz) frequency range. To assess the ability of THz spectroscopy to distinguish structurally similar solutes in biologically relevant aqueous environments, concentrated aqueous solutions of glucose, galactose, gluconic acid, and sucrose were examined without modifying the liquid circuit or pump parameters. Despite their high viscosities, the liquid-jet system consistently produced a stable, continuous liquid sheet, ensuring reproducible measurement conditions and facilitating the detection of subtle differences in THz transmission.

\begin{figure}[t] 
    \centering 
    \includegraphics{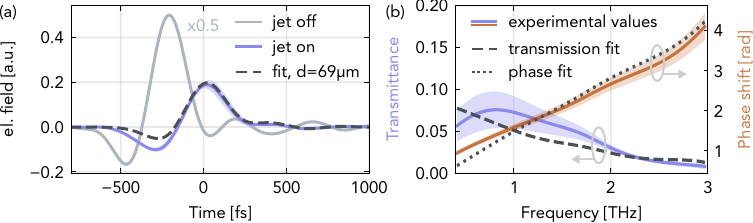} 
    \caption{Determination of the absolute sheet thickness from THz transmission through a saturated aqueous sucrose solution. (a) Measured THz electric field transmitted through air (jet off) and through the liquid sheet (jet on), together with the fitted model. (b) Measured and fitted spectral transmittance and phase shift. Shaded areas indicate the standard deviation of the measurement. The fitted model determines a sheet thickness of $d=\SI{69}{\micro\metre}$.} 
    \label{fig:thickness} 
\end{figure}

For THz field-resolved spectroscopy, broadband THz pulses were generated by optical rectification in a $\SI{1}{\milli\metre}$-thick ZnTe crystal, following the experimental configuration described in \cite{scheffter2024compressed}. The THz beam was directed through an enclosed optical path under a controlled atmosphere, with the relative humidity maintained at approximately $\SI{50}{\percent}$ to promote measurement reproducibility. A $4f$ optical configuration consisting of off-axis parabolic mirrors was used to focus the THz radiation onto the liquid sheet \cite{tarekegne_subcycle_2020}. The liquid sheet was positioned at the focal plane of the first parabolic mirror, where the THz beam exhibited a $1/e^2$ intensity diameter of $\SI{760}{\micro\metre}$. 

This ensured that the THz interaction was predominantly confined to the flat $1\times\SI{1}{mm^2}$ central region of the sheet (RMS thickness variation $\SI{2.9}{\micro\metre}$, \autoref{fig:Figure2}d), minimizing the influence of thickness variations near its boundaries. Furthermore, the liquid sheet was oriented perpendicular to the THz propagation axis to achieve near-normal incidence, thereby minimizing the optical path length through the liquid and reducing refraction-induced beam deviations and astigmatic distortions associated with oblique incidence and the curved sheet boundaries. The time-dependent electric field of the THz pulses transmitted through the liquid sheet was characterized by electro-optic sampling (EOS) using a $\SI{0.1}{\milli\metre}$-thick ZnTe detection crystal. To reconstruct the temporal evolution of the THz electric field, an acousto-optic delay line operating at kilohertz scanning rates was integrated into the optical probe beam path. This enabled rapid scanning of the relative time delay between the THz and probe pulses \cite{scheffter2024compressed}.

\begin{figure}[t] 
    \centering 
    \includegraphics{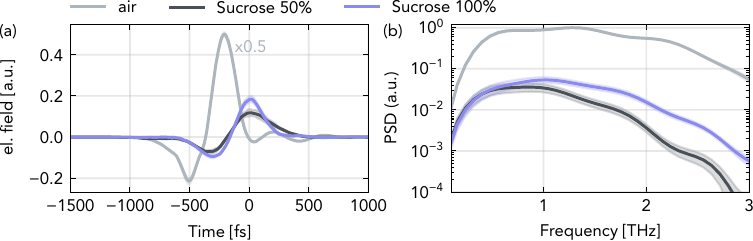} 
    \caption{THz measurement of $\SI{50}{\percent}$ and $\SI{100}{\percent}$ saturated sucrose solutions: (a) measured THz electric field waveform and (b) corresponding power spectral densities.} 
    \label{fig:fig3} 
\end{figure}

Prior to spectroscopic measurements, the absolute thickness of the liquid sheet was determined from THz transmission measurements of a saturated aqueous sucrose solution, referenced to a measurement without the liquid sheet in the beam path. The complex transmission was modeled as that of a free-standing planar slab at normal incidence, including the Fresnel transmission at both liquid--air interfaces, the propagation phase and attenuation relative to air, multiple internal reflections, and a free amplitude factor accounting for geometric losses. The refractive index $n$ and extinction coefficient $\kappa$ were taken from Ref.~\cite{refIndex_Sucrose}. The sheet thickness was obtained by fitting the modeled transmitted field to the measured THz waveform, as shown in \autoref{fig:thickness}a. The corresponding spectral transmittance and phase shift of the measurement and the fit are compared in \autoref{fig:thickness}b. The fit yields a sheet thickness of $d = \SI{69}{\micro\metre}$ in the central region of the sheet probed by the THz beam.

Further THz field-resolved measurements were performed on aqueous sucrose solutions at nominal concentrations corresponding to $\SI{50}{\percent}$ and $\SI{100}{\percent}$ of saturation. The transmitted THz electric-field waveforms and their corresponding power spectral densities are presented in \autoref{fig:fig3}(a) and (b), respectively. The low standard deviation across 10 repeated measurements demonstrates the excellent reproducibility and stability of the liquid-jet platform, even for highly concentrated solutions. Furthermore, the increased THz attenuation at lower sucrose concentrations, caused by a higher concentration of strongly absorbing water, confirms the sensitivity of the setup to concentration-dependent changes in the aqueous environment.

\begin{figure}[t]
    \centering
    \includegraphics{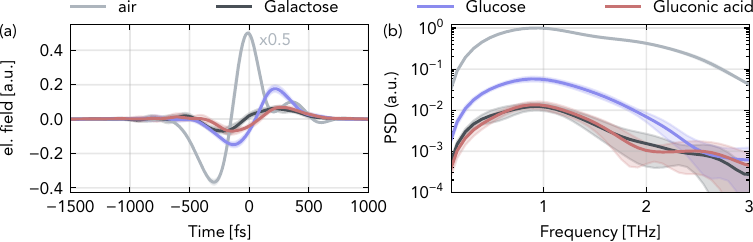}
    \caption{THz measurement of different saturated aqueous solutions: (a) measured THz electric field waveform and (b) corresponding power spectral densities.}
    \label{fig:fig4}
\end{figure}

Building on these results, saturated aqueous solutions of galactose, glucose and gluconic acid were subsequently measured under identical fluidic conditions. Distinct differences in the measured electric-field waveforms and their respective spectra could be resolved across the investigated solutes (\autoref{fig:fig4}). These findings demonstrate the sensitivity and stability of the liquid-jet platform and highlight its potential for field-resolved spectroscopy of highly concentrated aqueous solutions, including the differentiation of structurally similar monosaccharides in water.

\section{Conclusion}

In this work, we developed and characterized a stable, windowless liquid-sheet platform for field-resolved terahertz (THz) spectroscopy of highly viscous and strongly absorbing aqueous solutions. The system combines a monolithic 3D-printed colliding-jet nozzle with a dual-pump recirculation configuration, enabling continuous sample renewal and stable sheet formation even at high solute concentrations. By eliminating conventional sample-cell windows, the platform avoids additional absorption, dispersion, and reflection artifacts while providing a nearly planar interaction region suitable for transmission spectroscopy.

The spatial geometry and temporal stability of the liquid sheet were characterized using quantitative phase imaging (QPI) with a saturated aqueous glucose solution. QPI revealed a spatially varying thickness distribution with a flat central region, in which the RMS and peak-to-valley thickness variations remained at $2.9 \pm \SI{1.0}{\micro\metre}$ and $12.8 \pm \SI{3.3}{\micro\metre}$, respectively, over $\SI{20}{\second}$ under steady-state operating conditions.

The spectroscopic capabilities of the platform were demonstrated using concentrated aqueous solutions of sucrose, glucose, galactose, and gluconic acid. Field-resolved THz measurements enabled the determination of the absolute sheet thickness of $\SI{69}{\micro\metre}$ for a saturated sucrose solution as well as revealed concentration-dependent attenuation and distinguishable transmission responses among the investigated solutes, including the structurally similar monosaccharides glucose and galactose.

These results establish an experimental platform for THz spectroscopy of concentrated aqueous solutions that are difficult to investigate using conventional window-based sample geometries. The combination of stable liquid delivery and spatially resolved thickness characterization provides a foundation for future quantitative studies of solute-dependent dielectric responses, hydration dynamics, and intermolecular interactions in biologically relevant aqueous systems.

\section*{Acknowledgment}
This work was supported by research funding from the Max Planck Society and funding from the ERC Consolidator Grant ID: 101125670. K.S. acknowledges the Erlangen Graduate School scholarship in Advanced Optical Technologies by the Bavarian State Ministry for Science and Art. K.S. is part of the Max Planck School of Photonics, supported by the German Federal Ministry of Education and Research (BMBF), the Max Planck Society, and the Fraunhofer Society. AI-assisted tools were used to refine the language and improve the manuscript's clarity.

\section*{Authors' contributions} HF, KS, and LM designed the experiment. KS and JK developed the experimental setup. KS, JK, JW, and EA performed the measurements. AOY developed the nozzle. KS, JK, JW, and HF wrote the manuscript. All authors reviewed the manuscript. 

\bibliography{bib}
\end{document}